\documentclass[preprint,12pt]{elsarticle}

\usepackage{amsmath}
\usepackage{amsthm}
\usepackage{amssymb}
\usepackage{wasysym}
\usepackage{xcolor}
\usepackage{booktabs}
\usepackage{multirow}
\usepackage{makecell}
\usepackage{graphicx}
\usepackage[hidelinks]{hyperref}
\usepackage[linesnumbered,ruled,vlined]{algorithm2e}

\usepackage{etoolbox}

\makeatletter
\patchcmd{\pprintMaketitle}
  {\vskip36pt}
  {\vskip12pt}
  {}{}
\makeatother

\newtheorem{theorem}{Theorem}
\newtheorem{definition}{Definition}
\newtheorem{prop}{Proposition}
\newtheorem{remark}{Remark}
\newtheorem{assum}{Assumption}

\newtheorem*{theorem*}{Theorem}
\newtheorem*{lemma*}{Lemma}
\newtheorem{lemma}{Lemma}

\def\ourestname{IEF} 

\begin{document}

\begin{frontmatter}

\title{Impact Echo Field \\ for Percolation Threshold Estimation}

\author[inst1,inst2]{Iryna Zabarianska}

\author[inst2,inst1]{Ivan V. Kozitsin}
\ead{kozitsin.ivan@mail.ru}



\affiliation[inst1]{
  organization={Moscow Independent Research Institute of Artificial Intelligence},
  country={Russia}
}

\affiliation[inst2]{
  organization={V. A. Trapeznikov Institute of Control Sciences of Russian Academy of Sciences},
  country={Russia}
}

\begin{abstract}


Estimating the percolation threshold of complex networks is a fundamental problem in network science, with applications ranging from assessing network robustness to modelling the spread of epidemics. In this work, we propose \textbf{Impact Echo Field} (\ourestname{}), a novel estimator of the bond percolation threshold based on the concept of the branching factor. \ourestname{} examines critical branching behaviour in multiple local neighbourhoods of the graph and uses these local responses to infer the global percolation threshold. Unlike many existing estimators, which require access to the full network topology, \ourestname{} relies, by construction, only on local network information, making it applicable in partially observable environments and trivially parallelizable. Moreover, it naturally accounts for overlapping paths and cycles within the explored neighbourhoods. We establish the asymptotic consistency of the proposed estimator under local weak convergence, allowing for cycles in the limiting graph and thereby providing theoretical guarantees beyond the locally tree-like setting commonly considered in the literature. We evaluate \ourestname{} on synthetic and real-world networks and show that, across all benchmarks considered, it achieves the lowest relative mean absolute error among the estimators tested.

\end{abstract}



\begin{highlights}
\item Impact Echo Field estimates bond percolation thresholds from local network data.
\item  The branching factor naturally accounts for local cycles within the explored layers.
\item Our estimator is consistent under local weak convergence, even on graphs with cycles.
\item The method is trivially parallelizable and may apply to partially observable networks.
\item Using three layers gives the lowest error on six of seven infrastructure networks.
\end{highlights}


\end{frontmatter}



\section{Introduction}
\label{sec:intro}

How can the local structure of a network reveal its global connectivity properties? This question is fundamental to network science, where understanding large-scale structural behaviour from local information is both theoretically challenging and practically important. Percolation theory provides a natural framework for investigating this relationship by studying how network connectivity changes under random removal of edges (bond percolation) or vertices (site percolation)~\cite{BollobasRiordan2006,Callaway2000HMF}. Specifically, \emph{the percolation threshold} characterizes the critical point at which a giant connected component emerges~\cite{NewmanStrogatzWatts2001,Bollobas2007TreeUGW}. This makes it an important quantity for assessing network robustness~\cite{AlbertEtAl2000, CohenEtAl2000}, understanding epidemic spreading in social networks~\cite{Newman2002Epidemic}, studying the resilience of infrastructure systems~\cite{Albert2004PowerGrid} and designing electrically conductive nanotube-polymer composites~\cite{Kim2025NanotubePolymer}.

However, estimating the percolation threshold from partial observations of a network remains difficult, as this threshold is a fundamentally global property. Indeed, many existing estimators are global methods that require access to the entire graph~\cite{NewmanZiff2001NZ,Karrer14NB,LinChenZhangZ17HighNB}, limiting their applicability in partially observable environments and complicating their parallelization. This motivates the development of novel percolation threshold estimators capable of inferring global connectivity behaviour from local network structure.



Our approach is based on the theory of \emph{branching processes}. Branching processes are stochastic models describing the evolution of a population in which each individual produces a random number of offspring~\cite{Jagers2005}. A fundamental quantity in these models is the mean offspring number, also known as the \emph{branching factor}, which determines whether the population is expected to die out or sustain growth. Branching processes have been extensively used to model population dynamics, the spread of infectious diseases, and the propagation of information~\cite{Jagers2005,Jacob2010, Watts2002Cascades}. Their connection to network science arises naturally when exploring a network outward from a given vertex, where newly reached vertices can be viewed as offspring generated by those in the preceding exploration layer. In this setting, the branching factor characterizes the expected growth of the explored neighbourhood. In percolation theory, this observation forms the basis of branching-process approximations for estimating the percolation threshold~\cite{CohenHavlin2004}.

In this paper, we address the problem of estimating the bond percolation threshold in complex networks with cycles using local structural information. We propose a novel estimator based on the branching factor approach. Unlike methods relying on locally tree-like approximations, our estimator naturally accounts for overlapping paths and cycles. We further establish the consistency of the new estimator under local weak convergence. Leveraging this theoretical framework, we develop a practical algorithm for percolation threshold estimation, named \textbf{Impact Echo Field} (\ourestname{}). The name is inspired by an ancient Greek practice of tapping marble statues at various points to detect internal cracks by listening to echoes. Similarly, \ourestname{} probes local neighbourhoods around multiple nodes to infer global connectivity from local responses. We evaluate our method on a degree-preserving randomization benchmark using various clustering coefficients, synthetic networks spanning different structural types, and real-world social and infrastructure networks. Our results demonstrate that \ourestname{} consistently achieves the lowest estimation error across the benchmarks considered and delivers competitive performance, frequently surpassing the approaches under consideration.


\section{Related Works}

In this section, we briefly review existing approaches for estimating the percolation threshold in real-world graphs. We cover analytical, spectral/ite\-rative, and global simulation methods and highlighting their limitations.

\paragraph{Analytical Estimators} Analytical estimators provide computationally efficient approximations based on macroscopic network statistics. The most commonly used approach is the Heterogeneous Mean-Field (HMF)~\cite{Callaway2000HMF}, which requires only the first two moments of the degree distribution. This method is known to be asymptotically accurate for uncorrelated, locally tree-like random networks. To account for clustering, motif-based methods extend HMF by incorporating prescribed subgraph structures, such as triangles, into the analysis~\cite{Newman2009ClMF,Miller2009,Gleeson2009,GleesonMelnik2009}. Another approach is to consider generative models that specify the distributions of motifs in the underlying network~\cite{Karrer2010MotifMF}. It is worth noting that tree-based theories can remain accurate for some clustered small-world networks~\cite{MelnikEtAl2011}. Nevertheless, approaches relying on local tree-likeness or predefined motifs may fail to capture complex dependencies and overlapping cyclic patterns in real-world graphs, potentially leading to systematic biases~\cite{Cirigliano25UniversalMF}.


\paragraph{Spectral and Iterative Estimators}
While mean-field methods rely on degree statistics or prescribed motifs, spectral and iterative methods exploit more detailed topological information. Spectral methods estimate the threshold via the inverse leading eigenvalue of network matrices. These methods progress from the Adjacency matrix, which is commonly used for dense graphs~\cite{Bollobas10Adj}, to the Non-Backtracking (NB) matrix, which excludes immediate backtracking and is particularly suitable for sparse networks~\cite{Karrer14NB}. Higher-order versions of the NB matrix extend the memory of non-backtracking walks to account for short loops~\cite{ZhangPan17TriangNB, LinChenZhangZ17HighNB}. In turn, iterative approaches (e.g., Belief Propagation) solve self-consistent message-passing equations, whose linear stability analysis yields the corresponding spectral criteria~\cite{Karrer14NB}. More recently, advanced message-passing approaches were proposed to account for short loops and their induced correlations~\cite{RadicchiCastellano2016,CantwellNewman2019MP,KirkleyCantwellNewman2021BP}, or to incorporate dependencies between messages arising from local cycles~\cite{WangDu26LoopyMP}.

However, these methods all face specific limitations. Theoretically, the adjacency-based criterion is asymptotically exact for suitable dense graphs, while the standard NB estimate (and its message-passing counterpart, Belief Propagation) is exact for sparse, locally tree-like networks~\cite{Bollobas10Adj,Karrer14NB}. Other estimators generally provide lower bounds or heuristic estimates, with asymptotic guarantees available only for specific graph classes,
such as infinite graphs with no cycles longer than
three~\cite{ZhangPan17TriangNB}. Computationally, spectral methods typically require access to the whole network structure, while iterative approaches involve repeated updates of messages across the entire graph, thereby limiting scalability. Moreover, a systematic comparison across 109 real networks found that the NB-based estimate is less predictive than the degree-moment estimate in more than 40\% of the cases~\cite{Radicchi2015}.

\paragraph{Global Simulations} 


Finally, global Monte Carlo simulations are widely used to obtain highly accurate estimates of the percolation threshold on finite graphs, serving as a reference for other methods~\cite{NewmanZiff2001NZ}. Yet, extrapolating these Monte Carlo threshold estimates to the thermodynamic limit requires finite-size scaling corrections, the form of which depends on both the network ensemble and the estimator used. While these corrections are well characterized for some canonical models, such as two-dimensional square-lattice percolation~\cite{ZiffNewman2002}, their applicability to more complex, heterogeneous, and clustered networks is less established. Additionally, these global approaches offer little explanatory insight into the underlying structural mechanisms that drive the percolation threshold. Furthermore, they require the full graph and the simulation state to be stored in memory, and have a sequential nature that may limit parallelization. 

In summary, the aforementioned methods face a fundamental trade-off: they rely on simplifying structural assumptions, require access to global network information, or incur substantial computational and memory costs, limiting their scalability to large graphs and applicability in partially observable environments. These limitations motivate our work on \ourestname{}, a scalable estimator that naturally captures local cycles, operates without loading the full graph, can be directly applied in partially observable environments, and is easily parallelized. Furthermore, we prove the asymptotic consistency of \ourestname{} on graphs with short cycles beyond the locally tree-like case.

\section{Notations}

Throughout the paper, we will use the following notations. Let \(G = (V, E)\) be a graph (also called a network), where $V$ is the set of vertices (nodes), $E$ is the set of edges, and \(N := |V|\). Below, all graphs are assumed to be undirected and connected. The degree of a vertex \(v \in V\) is denoted by \(\deg_G(v)\). The network structure is characterized by the degree distribution \(P(k)\), which represents the probability that a uniformly chosen vertex has degree \(k\). We use \(\langle k \rangle\) and \(\langle k^2 \rangle\) to denote the first and second moments of \(P(k)\), respectively, and we also define the ratio \(\kappa := \langle k^2 \rangle / \langle k \rangle\). By \(B_{r}(v)\) we denote the subgraph induced by vertices at distance at most \(r\) from \(v\in V\). 

\section{Background}\label{sec:background}

In this section, we provide background notions and information that are essential for presenting our main results. More specifically, we first recall some structural properties of graphs and introduce the notion of Benjamini–Schramm convergence in Subsection~\ref{subsec:struct_graphs}.We then define the branching factor and the percolation threshold for infinite networks in Subsection~\ref{subsec:branching_threshold}.

\subsection{Structural Properties of Graphs}\label{subsec:struct_graphs}

We begin by outlining some essential structural properties of graphs.

\begin{definition}\label{def:locally_finite}
	A graph \(G = (V, E)\) is said to be locally finite if every vertex in the graph has a finite degree, i.e., \(\deg_G(v) < \infty\) for all \(v \in V\). 
\end{definition}

As follows from Definition~\ref{def:locally_finite}, local finiteness holds trivially for any finite graph. This means that it is automatically satisfied for real-world networks. Moreover, this condition is typically imposed for the analysis of infinite graphs. Throughout this paper, we make the following assumption.

\begin{assum}\label{assum:locally_finite}
	All graphs considered in this paper are locally finite.
\end{assum}

To characterize the asymptotic local structure of graphs, we introduce the notion of \emph{Benjamini--Schramm convergence}~\cite{BenjaminiSchramm2001}. Let us consider a sequence of finite graphs \(\{G_n = (V_n, E_n)\}\) with \(|V_n| \to \infty\), where each graph has a root vertex \(\rho_n \in V_n\) chosen uniformly at random.

\begin{definition}\label{def:local_weak}
	The sequence of random rooted graphs \(\{(G_n, \rho_n)\}\) converges \emph{locally weakly} (sensu Benjamini–Schramm) to a random rooted graph \((G^*, \rho)\) if, for each fixed \(r\ge 0\), the ball \(B_{r}(\rho_n)\) converges in distribution (up to rooted isomorphism) to the ball \(B_r^*(\rho)\) of \(G^*\).
\end{definition}

Definition~\ref{def:local_weak} allows us to define several important classes of graphs. The following definition introduces the class of \emph{locally tree-like networks}.

\begin{definition}\label{def:locally_tree_like}
The sequence of random rooted graphs \(\{(G_n,\rho_n)\}\) is said to be asymptotically locally tree-like if, for any fixed radius \(r\geq0\), the ball \(B_r(\rho_n)\) is a tree with a probability that tends to one as \(n\to\infty\).
\end{definition}

Note that some important percolation threshold estimators rely on the assumption of local tree-likeness. For instance, the HMF prediction is asymptotically exact if the network is locally tree-like. Similarly, the NB approach implicitly relies on this assumption, as it is based on counting non-backtracking paths. In the absence of cycles within the explored neighbourhood, these paths correspond to distinctly new vertices. However, in the presence of cycles, different non-backtracking paths may lead to the same vertex, potentially causing overcounting.

To introduce the next definition, let us first recall a well-known fact about the degree distribution of neighbouring vertices. The \emph{size-biased degree distribution}~\cite{NewmanStrogatzWatts2001}, associated with a degree distribution \(P(k)\), describes the degree of a vertex reached by traversing a uniformly chosen edge and is given by

\[
P_{\mathrm{sb}}(k)
:=
\frac{kP(k)}{\langle k\rangle}.
\]

Using this, we are now in a position to define the \emph{Unimodular Galton--Watson tree}.

\begin{definition}
	The Unimodular Galton--Watson (UGW) tree associated with a distribution \(P(k)\) is a random rooted tree where the root degree is sampled from \(P(k)\) and the degrees of all other (non-root) vertices are sampled independently from \(P_{\mathrm{sb}}(k)\). Each non-root vertex has exactly one parent, and all its other neighbours are its children.
\end{definition}

The UGW tree describes the local structure of sparse networks whose neighbourhoods are asymptotically tree-like and whose degrees are asymptotically uncorrelated. Specifically, the UGW tree naturally arises as the local weak limit of the Erdős--Rényi random graph, the configuration model, \(d\)-regular graphs, and various other sparse random graph models (see~\cite{Bordenave2016,BeringerTimar2019}). 

\subsection{Branching Factor and Percolation Threshold}\label{subsec:branching_threshold}

We now turn to the concepts of the branching factor and the percolation threshold. Let \((G^*,\rho)\) be an infinite random rooted graph. By \(Z_r = Z_r(\rho, p)\) we denote the number of vertices in the same percolation cluster as \(\rho\) at a graph distance of \(r\) from \(\rho\) after bond percolation on \(G^*\) with edge retention probability \(p \in [0,1]\). That is, \(Z_0 = 1\) is the root itself, \(Z_1\) is the number of reachable neighbors, and so on. At probability \(p\), we define the \emph{asymptotic branching factor} of \(G^*\) as the limiting ratio of expected layer sizes:

\begin{equation}
    b_{G^*}(p) := \lim_{r \to \infty} \frac{\mathbb{E}^*[Z_r]}{\mathbb{E}^*[Z_{r-1}]}, \label{eq:true_bf}
\end{equation}
where \(\mathbb{E}^*[\cdot]\) is the expectation with respect to the distribution of the rooted graph \((G^*, \rho)\) and the realizations of bond percolation with retention parameter \(p\). 

We make the following assumption to ensure that Eq.~\eqref{eq:true_bf} is well-defined.

\begin{assum}\label{assum:convension}
Eq.~\eqref{eq:true_bf} is well-defined under three conditions. First, we assume that \(\mathbb{E}^*[Z_r]\) is finite for all \(r \geq 0\) and \(p \in [0,1]\), which guarantees that the expected layer sizes are finite. Note that Assumption~\ref{assum:locally_finite} already ensures that \(Z_r\) is finite. Second, to resolve the \(0/0\) indeterminacy that occurs when no vertices can be reached at distance \(r-1\), we adopt the convention that \(b_{G^*}(p) := 0\) whenever \(\mathbb{E}^*[Z_{r-1}] = 0\). This convention will be applied whenever a similar \(0/0\) situation arises. Finally, we assume that the limit exists.
\end{assum}

By Eq.~\eqref{eq:true_bf}, the asymptotic branching factor characterizes the growth of the percolation cluster explored from the root. Intuitively, vertices in successive distance layers from the root play a role analogous to generations in a branching process, which may die out or survive. If \(b_{G^*}(p)<1\), the expected layer sizes asymptotically decay, indicating subcritical behaviour. Conversely, \(b_{G^*}(p)>1\) indicates growth of the expected layer sizes and thus supercritical behaviour. The transition between these two regimes defines the \emph{percolation threshold}:
\begin{equation}
    p_c(G^*) := \inf \{p \in [0,1] : b_{G^*}(p) \ge 1\}. \label{eq:percolation_threshold}
\end{equation}

Note that for a broad class of graphs, the definition in Eq.~\eqref{eq:percolation_threshold} is not merely a convention, but it exactly coincides with the classical percolation threshold, which marks the transition between the absence and emergence of an infinite percolation cluster. This class comprises UGW trees, Galton--Watson trees, and positive regular nonsingular multitype Galton--Watson trees (see~\cite{Lyons1990HMFtoUGW}). Similar branching-process criteria have also been established for certain non-locally tree-like mo\-dels, including clique-cacti~\cite{BollobasRiordan2006}, and clustered random graph models~\cite{Newman2009ClMF, Allard2015}. 

\section{Results}\label{sec:lbfs}

In this section, we propose our novel method for estimating the bond-percolation threshold, which is based on computing the branching factor. In Subsection~\ref{subsec:lbfs_theo}, we  explain the theoretical framework of the method, with all proofs provided in~\ref{app:proofs}. Next, in Subsection~\ref{subsec:lbfs_algo}, we describe the practical implementation of our proposed percolation threshold estimator. Subsection~\ref{sec:experiments} presents the results of our numerical experiments, where we compare our method against several established estimators.

\subsection{Theoretical Framework}\label{subsec:lbfs_theo}
Let us consider bond percolation with edge retention probability $p\in[0,1]$ on a finite graph \(G = (V, E)\). We first define the \emph{$r$-truncated branching factor}:
\begin{equation}
    b(p, r) := \frac{\mathbb{E}[Z_r]}{\mathbb{E}[Z_{r-1}]}, \label{eq:truncated_branching}
\end{equation}
where \(Z_r = Z_r(\rho, p)\) denotes the number of vertices in the same percolation cluster as \(\rho\in V\) at a graph distance of \(r\geq1\) after percolation on $G$, and the expectation \(\mathbb{E}[\cdot]\) is taken over both the uniform choice of vertices \(\rho\) and the realizations of bond percolation. With this branching factor at hand, for a given value of $ r $, we can estimate the corresponding percolation threshold as the smallest probability at which \(b(p, r)\) crosses unity:
\begin{equation}
    p_c(r) := \inf \{p \in [0,1] : b(p, r) \ge 1\}. \label{eq:pc_r}
\end{equation}

The intuition behind this approach is that the branching factor $b(p,r)$ captures how the percolation cluster grows from one layer to the next as we move away from the root. At the critical regime, the expected number of newly reached vertices per vertex in the preceding layer is one.  On the other hand, for retention probabilities below the critical value, the number of reachable neighbours reduces, so the branching process becomes subcritical and may vanish, preventing emergence of a giant component. The estimate \(p_c(r)\) reflects precisely this transition.

It is worth noting that our approach can efficiently handle cases where
the underlying network is not locally tree-like. The reason is that, in the presence of cycles, a vertex in layer \(r\) may be reached through several distinct paths from the root. Intuitively, such multiple connections make the vertex harder to disconnect from the root, suggesting that the percolation threshold should be higher than under a tree-like approximations, which double-count overlapping paths. In contrast, branching factor $b(p,r)$ explicitly accounts for such overlaps caused by local cycles of length up to \(2r\), counting each newly reached vertex only once. This leads to a lower branching factor and, consequently, a more accurate estimate of the percolation threshold.  


The following argument explains how the above definitions can be extended to infinite graphs.

\begin{remark}
Eqs.~\eqref{eq:truncated_branching} and~\eqref{eq:pc_r} extend naturally to (possibly infinite) random rooted graphs \((G,\rho)\) arising as local weak limits (see Definition~\ref{def:local_weak}). In this setting, the expectation is taken jointly
over the randomness of the rooted graph and the bond
percolation process. This generalization is necessary because, for infinite
graphs, a uniform choice of \(\rho\) from the node set \(V\) is not possible,
as a uniform probability distribution on an infinite
set does not exist. 
\end{remark}

We now examine how our estimate~\eqref{eq:pc_r} relates to the HMF prediction, which for $\kappa > 2$ is defined as follows (see Eq.~15 of~\cite{RadicchiCastellano2015}):

$$p_c^{MF} := \frac{1}{\kappa - 1}.$$
To establish this comparison, we introduce an additional assumption on the percolation exploration process.

\begin{assum}\label{assum:uncorr_strong}
For every \(r\geq1\) and \(p\in(0,1]\), the expected number of new vertices reached through retained edges from a uniformly chosen vertex being at percolation distance \(r\) from the root is at most \(p(\kappa-1)\).
\end{assum}

Assumption~\ref{assum:uncorr_strong} controls the forward branching of vertices conditioned on being reached at a given percolation distance. We argue that this assumption is satisfied for UGW trees and arbitrary \(d\)-regular graphs, regardless of their cyclic structure (see~\ref{app:proof_examples} for details). More generally, in real-world networks, this condition may also hold because of clustering, since multiple paths may lead to already visited vertices, thereby reducing the number of new neighbours discovered during the exploration.

The following proposition demonstrates that, under Assumption~\ref{assum:uncorr_strong}, our estimator is bounded below by the HMF prediction. Furthermore, it shows that for UGW trees, where HMF is exact~\cite{Lyons1990HMFtoUGW} and NB is asymptotically exact~\cite{LouvarisWiseYehuda2024}, our estimator is exact.

\begin{prop}\label{prop:hmf_bound}
Consider a graph \(G\) with a finite second moment \(\langle k^2 \rangle < \infty\) and suppose that Assumption~\ref{assum:uncorr_strong} holds. Then, for any \(r \ge 2\)
\begin{equation}\label{eq:vs_hmf}
    p_c(r) \ge p_c^{MF} := \frac{1}{\kappa - 1}.
\end{equation}
Furthermore, if \(G\) is a UGW tree, then the bound is attained: \(p_c(r) = p_c^{MF}\).
\end{prop}
\noindent See~\ref{app:proof_prop} for proof.

We next establish the asymptotic consistency of our estimator \(p_c(r)\) with respect to the percolation threshold \(p_c(G^*)\) under local weak convergence.

\begin{theorem}\label{thm:lbfs_consistency}
Consider a sequence of finite graphs \(\{G_n = (V_n, E_n)\}\) with \(|V_n| \to \infty\) and uniformly bounded maximum degree (i.e., there exists a constant \(\Delta < \infty\) such that \( \sup_n \max_{v \in V_n} \deg_{G_n}(v) \le \Delta\)), which converges locally weakly to a rooted infinite graph \((G^*, \rho)\). Let \(b_n(p, r)\) and \(p_c^{n}(r)\) denote the \(r\)-truncated branching factor and the percolation threshold estimate for \(G_n\), as defined in Eqs.~\eqref{eq:truncated_branching} and~\eqref{eq:pc_r}, respectively. Then, for any \(p \in [0, 1]\), we have
\begin{equation}\label{eq:cons_bf}
    \lim_{r \to \infty} \lim_{n \to \infty} b_n(p, r) = b_{G^*}(p).
\end{equation}
Furthermore, if the functions \(p \mapsto \lim_{n \to \infty} b_n(p, r)\) and \(p \mapsto b_{G^*}(p)\) are strictly increasing and continuous around their first crossing of unity, and, for all sufficiently large \(r\), the former attains unity at exactly one point, then:
\begin{equation}\label{eq:cons_pc}
    \lim_{r \to \infty} \lim_{n \to \infty} p_c^{n}(r) = p_c(G^*).
\end{equation}
\end{theorem}

Furthermore, if the functions \(p \mapsto \lim_{n \to \infty} b_n(p, r)\) and \(p \mapsto b_{G^*}(p)\) are strictly increasing and continuous around their first crossing of unity, and, for all sufficiently large \(r\), the first function crosses unity only once, then:

and for all sufficiently large \(r\), crossing of unity \(p \mapsto \lim_{n \to \infty} b_n(p, r)\) is
unique

\noindent See~\ref{app:proof_thm} for proof.  Importantly, the theorem does not rely on any local tree-likeness assumptions on the graphs and only requires the branching factors to be well-defined (see Assumption~\ref{assum:convension}).

Let us now briefly discuss the role of the continuity and strict monotonicity assumptions on the branching factors \(\lim_{n\to\infty} b_n(p,r)\) and \(b_{G^*}(p)\), required for~\eqref{eq:cons_pc}. These are standard regularity conditions in percolation theory  that ensure the crossing point is well-defined and locally unique (see, e.g., ~\cite{NewmanStrogatzWatts2001, Riordan2012}). From a physical perspective, these conditions are typically associated with continuous (second-order) percolation transitions, in which the giant-component density emerges continuously~\cite{DSouza2019Explosive}.




\begin{algorithm}[!t]
\caption{\ourestname{} (Impact Echo Field Estimator)}
\label{alg:lbfs}
\KwIn{Graph \(G=(V,E)\), sample of nodes \(S\subseteq V\) of size $n_{sample}:=|S|$, radius \(r\), number of percolation simulations \(n_{sims}\), grid of $J\geq 1$ probabilities \(\mathcal{P} = \{p_j\}_{j=0}^J\), where \(0=p_0 <\ldots<p_J=1\).}
\KwOut{Estimated threshold \(\hat{p}_c(r)\)}
Initialize \(\hat{Z}_d(p) \leftarrow 0\) for all \(p \in \mathcal{P}\) and \(d \in \{1,\dots,r\}\)\;

\ForEach{root vertex \(\rho \in S\)}{
    Extract the \(r\)-neighbourhood \(B_{r}(\rho)\)\;\label{line:extract}
    \ForEach{simulation \(i \in \{1,\dots,n_{sims}\}\)}{
        \ForEach{probability \(p \in \mathcal{P}\)}{
            Run bond percolation on \(B_{r}(\rho)\) with probability \(p\), obtaining subgraph \(B_{r}^{(i, p)}(\rho)\)\;\label{line:percolation}
            Run BFS from \(\rho\) on subgraph \(B_{r}^{(i, p)}(\rho)\)\ to compute layer sizes \(Z_d^{(i)}(\rho, p)\)\;
            Accumulate \(\hat{Z}_d(p) \mathrel{+}= \frac{1}{n_{sample} \cdot n_{sims}} \cdot Z_d^{(i)}(\rho,p)\)\;
        }
    }
}

\ForEach{probability \(p \in \mathcal{P}\)}{
    Compute branching factor \(\hat{b}(p, r) = \hat{Z}_r(p) / \hat{Z}_{r-1}(p)\)\;
}
Find the smallest $j$ such that \(\hat{b}(p_j, r) \leq 1\) and \(\hat{b}(p_{j+1}, r) > 1\)\;
Estimate \(\hat{p}_c(r)\) by linearly interpolating the crossing point between \(\hat{b}(p_j, r)\) and \(\hat{b}(p_{j+1}, r)\) at the level \(1\)\;
\Return{\(\hat{p}_c(r)\)}
\end{algorithm}

\subsection{Practical Algorithm}\label{subsec:lbfs_algo}

We develop a practical algorithm to estimate the percolation threshold based on the theory from \wasyparagraph\ref{subsec:lbfs_theo}, and call it \textbf{\ourestname{}} (see Algorithm~\ref{alg:lbfs}). The algorithm proceeds as follows. First, to estimate the expectations \(\mathbb{E}[Z_d]\) for \(d \in \{1, \dots, r\}\) in the \(r\)-truncated branching factor definition~\eqref{eq:truncated_branching}, we perform Monte Carlo simulations on the neighbourhood subgraphs \(B_{r}(\cdot)\) extracted around a sampled set of root nodes. Next, for various values of \(p\), we compute the layer sizes \(Z_d(\cdot, p)\) in each realization using Breadth-First Search (BFS). The final percolation threshold estimate is then obtained by locating the point where the estimated branching factor crosses unity (see Eq.~\eqref{eq:pc_r}).

\paragraph{Implementation details}
In practice, to ensure stable estimates, we employ degree-stratified sampling, a classical approach that controls variance while providing unbiased estimates in heavy-tailed networks, where rare large hubs can cause extreme fluctuations under uniform sampling. Specifically, we partition vertices into disjoint degree classes (e.g., low, medium, and high degree) and sample an equal number of roots from each class. For each class, we compute the mean layer size by averaging \(Z_d^{(i)}(\rho,p)\) over the roots sampled from that class and over the simulations. We then combine these per-class means into the overall estimate $\hat{Z}_d(p)$ as a weighted average, with each class weighted proportionally to its number of nodes.

To further enhance robustness, we cap the largest 5\% of values. Even with stratification, a single simulation can yield an extreme outlier if a sampled root is connected to a large hub, which can skew the average. To limit the influence of such outliers, for each simulation \(i\), probability \(p \in \mathcal{P}\), and layer $d$, we collect the weighted layer sizes \(w_\rho Z_d^{(i)}(\rho, p)\) across all sampled roots \(\rho \in S\) (where \(w_\rho\) denotes the stratification weight of root \(\rho\)), identify the 95th percentile of these values, and cap any larger values at this threshold.

\paragraph{Computational cost}
The \ourestname{} algorithm iterates over the sampled nodes, simulations, and points on the probability grid, running local percolation and BFS at each step, for a total of \(\mathcal{O}(n_{sample} \cdot n_{sims} \cdot |\mathcal{P}| \cdot \langle B_r \rangle)\) operations (where $\langle B_r \rangle$ denotes the average number of vertices and edges in \(r\)-neighbourhood around a uniformly sampled roots). To reduce this cost, one can eliminate the factor \(|\mathcal{P}|\) using the incremental approach of the Newman-Ziff algorithm (see~\cite{NewmanZiff2001NZ} for details). Additionally, because the sampled roots can be explored independently, the algorithm is \emph{trivially parallelizable} without synchronization overhead during exploration.

Regarding memory, \ourestname{} operates solely on local subgraphs of size \(\mathcal{O}(\langle B_r \rangle)\) on average, thereby eliminating the need to load the entire graph. This allows the algorithm to scale to massive networks that cannot be loaded into RAM.

\subsection{Experiments}\label{sec:experiments}

We evaluate our method on three benchmarks, using Monte Carlo estimates of the percolation threshold as a \emph{reference} for finite graphs (see~\ref{app:monte_carlo} for details). To demonstrate how our method captures local topological changes, we employ a Degree-Preserving Randomization benchmark (Subsection~\ref{subsec:dpr_bench}). Next, we validate our method on synthetic networks generated by five different models (Subsection~\ref{subsec:synth_bench}). Finally, to demonstrate its practical applicability, we estimate the percolation threshold on various real-world social and infrastructure networks (Subsection~\ref{subsec:real_bench}). Throughout these experiments, we compare \ourestname{} against several established estimators: Heterogeneous Mean-Field (HMF), Adjacency (Adj)~\cite{Bollobas10Adj}, Non-Backtracking (NB)~\cite{Karrer14NB}, Triangle Non-Backtracking (Triangle NB)~\cite{ZhangPan17TriangNB}, High-Order Non-Backtracking (High-Order NB)~\cite{LinChenZhangZ17HighNB} for 4-cycles, and Loopy Message Passing (Loopy MP)~\cite{WangDu26LoopyMP} with a sample size of 1000. All baseline methods are implemented as described in the original publications. For \ourestname{}, we use $n_{sample}=100$ and $n_{sims}=100$ across all experiments. In addition, we conduct further ablation studies on \ourestname{} method parameters in~\ref{app:add_exp}.

\begin{table}[!t]
\centering
\caption{Percolation threshold estimates for the Degree-Preserving Randomization Benchmark with varying swapping percentage. For each stage, we also report the clustering coefficient (C). The best results are \textbf{bolded}.}
\label{tab:dpr_results}
\resizebox{\textwidth}{!}{%
\begin{tabular}{c | c c c c c c c c c}
\toprule
\multirow{2}{*}{\makecell{Swapping \%,\\Clustering (C) }} & \multirow{2}{*}{\makecell{Monte\\Carlo}} & \multicolumn{2}{c}{\ourestname{}} & \multirow{2}{*}{HMF} & \multirow{2}{*}{Adj} & \multirow{2}{*}{NB} & \multirow{2}{*}{\makecell{Triangle\\NB}} & \multirow{2}{*}{\makecell{High-Order\\NB}} & \multirow{2}{*}{\makecell{Loopy\\MP}} \\
\cmidrule(lr){3-4}
& & \(r=2\) & \(r=3\) & & & & & & \\
\midrule
0\%, \(C=0.584\)   & 0.378 & 0.185 & 0.260 & 0.160 & 0.078 & 0.086 & 0.087 & 0.093 & \textbf{0.305} \\
1\%, \(C=0.550\)   & 0.320 & 0.187 & 0.240 & 0.160 & 0.079 & 0.086 & 0.087 & 0.093 & \textbf{0.256} \\
5\%, \(C=0.434\)   & 0.229 & 0.175 & \textbf{0.193} & 0.160 & 0.083 & 0.091 & 0.093 & 0.099 & 0.182 \\
10\%, \(C=0.321\)  & 0.211 & 0.174 & \textbf{0.177} & 0.160 & 0.089 & 0.100 & 0.102 & 0.108 & 0.157 \\
20\%, \(C=0.177\)  & 0.175 & 0.172 & \textbf{0.173} & 0.160 & 0.104 & 0.124 & 0.126 & 0.133 & 0.138 \\
40\%, \(C=0.055\)  & 0.169 & \textbf{0.168} & 0.161 & 0.160 & 0.123 & 0.147 & 0.149 & 0.149 & 0.140 \\
60\%, \(C=0.016\)  & 0.177 & \textbf{0.164} & 0.158 & 0.160 & 0.130 & 0.154 & 0.155 & 0.155 & 0.149 \\
80\%, \(C=0.005\)  & 0.171 & \textbf{0.167} & 0.162 & 0.160 & 0.132 & 0.156 & 0.157 & 0.157 & 0.155 \\
100\%, \(C=0.002\) & 0.177 & \textbf{0.166} & 0.164 & 0.160 & 0.133 & 0.158 & 0.158 & 0.158 & 0.158 \\
\midrule
\multicolumn{2}{c}{rMAE (\%)} & 17\% & \textbf{13\%} & 22\% & 46\% & 38\% & 37\% & 35\% & 18\% \\
\bottomrule
\end{tabular}%
}
\end{table}

\subsubsection{Degree-Preserving Randomization Benchmark}\label{subsec:dpr_bench}


We validate our method on a sequence of graphs with varying clustering coefficients. Our starting point is a random geometric graph (RGG)~\cite{Penrose2003RGG} with $N = 10000$ nodes and a connection radius of $0.014$, which is characterized by numerous overlapping cycles of different lengths. To generate the sequence, we apply the Degree-Preserving Randomization procedure~\cite{Clerck2027DegreePreserving}. During this procedure, edges are randomly swapped without altering the node degrees (see~\ref{app:degree_preserving} for details). This benchmark captures the effect of local topology by keeping the degree sequence fixed as clustering decreases, allowing us to observe how each method responds to the structural transition from a highly clustered network toward a locally tree-like graph.


We compare \ourestname{} with the other mentioned percolation threshold estimators on this benchmark by increasing the swapping percentage, as shown in Table~\ref{tab:dpr_results}. Our method is calculated for two radii, $r=2$ and $r=3$, which capture cycles up to length 4 (triangles and squares) and length 6, respectively.

One can notice that the HMF estimator remains constant across all stages because it relies exclusively on the degree distribution, which is preserved by construction. By contrast, classical spectral methods (Adjacency, standard Non-Backtra\-cking, and its higher-order variants) exhibit their worst performance on the highly clustered graph, yielding more accurate estimates in the final stages, when clustering is low. The Loopy MP method gives the closest estimate on the initial network but shows a performance drop in the intermediate regime. This regime is characterized by random long-range edges that can form cycles of length greater than three. Finally, to summarize performance across all stages, we compute the relative mean absolute error (rMAE) by averaging $\lvert\hat{p}_c - p_c^{MC}\rvert / p_c^{MC} \cdot 100\%$ over all graphs in the benchmark, where $p_c^{MC}$ denotes the Monte Carlo estimate of the percolation threshold. At $r=3$, \ourestname{} yields the lowest rMAE among competitors.

\begin{table}[!t]
\centering
\caption{Percolation threshold estimates on synthetic networks (ER, BA, WS, Cactus and Stick3D models). The best results are \textbf{bolded}.}
\label{tab:synth_results}
\resizebox{\textwidth}{!}{%
\begin{tabular}{c | c c c c c c c c c}
\toprule
\multirow{2}{*}{\makecell{Network}} & \multirow{2}{*}{\makecell{Monte\\Carlo}} & \multicolumn{2}{c}{\ourestname{}} & \multirow{2}{*}{HMF} & \multirow{2}{*}{Adj} & \multirow{2}{*}{NB} & \multirow{2}{*}{\makecell{Triangle\\NB}} & \multirow{2}{*}{\makecell{High-order\\NB}} & \multirow{2}{*}{\makecell{Loopy\\MP}} \\
\cmidrule(lr){3-4}
& & \(r=2\) & \(r=3\) & & & & & & \\
\midrule
ER & 0.179 & 0.166 & \textbf{0.168} & 0.167 & 0.140 & 0.167 & 0.167 & 0.167 & 0.167 \\
BA & 0.161 & 0.053 & 0.053 & 0.046 & 0.036 & 0.061 & 0.061 & \textbf{0.062} & \textbf{0.062} \\
WS & 0.275 & 0.223 & \textbf{0.258} & 0.196 & 0.162 & 0.195 & 0.202 & 0.211 & 0.233 \\
Cactus & 0.858 & 0.526 & \textbf{0.603} & 0.509 & 0.220 & 0.426 & 0.403 & 0.498 & 0.560 \\
Stick3D & 0.251 & 0.206 & \textbf{0.213} & 0.194 & 0.126 & 0.152 & 0.156 & 0.160 & 0.189 \\
\midrule
\multicolumn{2}{c}{rMAE (\%)} & 30\% & \textbf{25\%} & 34\% & 53\% & 38\% & 37\% & 34\% & 29\% \\
\bottomrule
\end{tabular}%
}
\end{table}

\subsubsection{Synthetic Benchmark} \label{subsec:synth_bench}
We evaluate our method on networks generated by five synthetic models with different structural properties. These include the locally tree-like Erdős–Rényi (ER) model~\cite{Erdos1959}, the hub-dominated scale-free Barabási–Albert (BA) model~\cite{Barabasi1999}, the highly clustered Watts–Strogatz (WS) model~\cite{Watts1998}, the tree-of-cycles Cactus model~\cite{Moeller2023}, and the three-dimensional nanotube-polymer stick model (Stick3D) for conductive pathways~\cite{Kim2025NanotubePolymer} (see~\ref{app:stick3d} for details). We initially generate each network with $N=30000$ nodes and retain only its largest connected component, which may slightly reduce $N$ (see~\ref{app:synth_params} for the remaining model parameters). The results are shown in Table~\ref{tab:synth_results}. Across all graphs, \ourestname{} achieves the lowest rMAE at $r=3$.

\begin{table}[!t]
\centering
\caption{Percolation threshold estimates on social networks.  The networks are ordered by increasing size $N$ from top to bottom. The best results are \textbf{bolded}.}
\label{tab:social_results}
\renewcommand{\arraystretch}{1.2} 
\resizebox{\textwidth}{!}{%
\begin{tabular}{c | c c c c c c c c}
\toprule
\makecell{Network} & \makecell{Monte\\Carlo} & \makecell{\ourestname{}\\r=2} & HMF & Adj & NB & \makecell{Triangle\\NB} & \makecell{High-Order\\NB} & \makecell{Loopy\\MP} \\
\midrule
TV-shows & 0.133 & 0.040 & 0.039 & 0.016 & 0.016 & 0.016 & 0.016 & \textbf{0.070} \\
GrQc           & 0.169 & 0.059 & 0.059 & 0.022 & 0.023 & 0.023 & 0.023 & \textbf{0.096} \\
LastFM-Asia   & 0.078 & 0.047 & 0.041 & 0.026 & 0.027 & 0.027 & 0.027 & \textbf{0.058} \\
HepTH      & 0.129 & \textbf{0.086} & 0.083 & 0.032 & 0.033 & 0.034 & 0.034 & 0.065 \\
CondMat    & 0.078 & \textbf{0.053} & 0.047 & 0.026 & 0.028 & 0.028 & 0.029 & 0.035 \\
Deezer-HR    & 0.029 & 0.031 & \textbf{0.029} & 0.021 & 0.022 & 0.022 & 0.021 & 0.021 \\
DBLP          & 0.103 & \textbf{0.059} & 0.048 & 0.009 & 0.009 & 0.009 & 0.009 & 0.032 \\
Amazon   & 0.191 & 0.097 & 0.095 & 0.042 & 0.048 & 0.048 & 0.050 & \textbf{0.124} \\
\midrule
\multicolumn{2}{c}{rMAE (\%)} & \textbf{42\%} & 45\% & 73\% & 71\% & 71\% & 71\% & 44\% \\
\bottomrule
\end{tabular}%
}
\end{table}

\begin{table}[!t]
\centering
\caption{Percolation threshold estimates on spatial infrastructure networks. The networks are ordered by increasing size $N$ from top to bottom. The best results are \textbf{bolded}.}
\label{tab:infra_results}
\renewcommand{\arraystretch}{1.2}
\resizebox{\textwidth}{!}{%
\begin{tabular}{c | c c c c c c c c c}
\toprule
\multirow{2}{*}{\makecell{Network}} & \multirow{2}{*}{\makecell{Monte\\Carlo}} & \multicolumn{2}{c}{\ourestname{}} & \multirow{2}{*}{HMF} & \multirow{2}{*}{Adj} & \multirow{2}{*}{NB} & \multirow{2}{*}{\makecell{Triangle\\NB}} & \multirow{2}{*}{\makecell{High-order\\NB}} & \multirow{2}{*}{\makecell{Loopy\\MP}} \\
\cmidrule(lr){3-4}
& & $r=2$ & $r=3$ & & & & & & \\
\midrule
PolishGrid & 0.613 & 0.454 & \textbf{0.535} & 0.463 & 0.240 & 0.396 & 0.403 & 0.415 & 0.484 \\

USpowerGrid & 0.736 & 0.417 & \textbf{0.442} & 0.348 & 0.134 & 0.161 & 0.167 & 0.177 & 0.393 \\
RTE7000     & 0.615 & 0.359 & \textbf{0.444} & 0.358 & 0.200 & 0.336 & 0.371 & 0.373 & 0.438 \\
ACTIVSg10k  & 0.673 & 0.475 & \textbf{0.540} & 0.428 & 0.208 & 0.315 & 0.332 & 0.356 & 0.448 \\
ACTIVSg70k  & 0.708 & 0.461 & \textbf{0.665} & 0.482 & 0.147 & 0.186 & 0.195 & 0.211 & 0.538 \\
city-LA     & 0.706 & 0.492 & \textbf{0.523} & 0.455 & 0.223 & 0.309 & 0.334 & 0.345 & 0.518 \\
city-London & 0.710 & 0.534 & 0.539 & 0.493 & 0.230 & 0.325 & 0.335 & 0.344 & \textbf{0.554} \\
\midrule
\multicolumn{2}{c}{rMAE (\%)} & 33\% & \textbf{22\%} & 36\% & 71\% & 57\% & 54\% & 53\% & 29\% \\
\bottomrule
\end{tabular}%
}
\end{table}

\subsubsection{Real-World Benchmark}\label{subsec:real_bench}

To validate our method on real-world data, we test it on social and logistical networks. We use $r=2$ for social networks to capture their natural ``friends of friends'' locality, and test both $r=2$ and $r=3$ for infrastructure networks. A detailed description of all evaluated networks is provided in~\ref{app:real_networks}.

The results in Tables~\ref{tab:social_results} and~\ref{tab:infra_results} show that \ourestname{} provides competitive estimates of the percolation threshold on both classes of networks. On social networks (Table~\ref{tab:social_results}), which are characterized by heterogeneous degrees and high clustering, \ourestname{} achieves the best or second-best performance. On infrastructure networks (Table~\ref{tab:infra_results}), which are spatial lattices with massive diameters and an abundance of long cycles, \ourestname{} demonstrates strong performance. Overall, \ourestname{} achieves the lowest rMAE within each class.

\section{Discussion}\label{sec:discussion}
\label{sec:discussion}


Our contributions include the development of a novel percolation threshold estimator based on branching process theory. This estimator naturally accounts for overlapping paths and local cycles, and it outperforms or achieves competitive performance compared with widely used percolation threshold estimators across both synthetic benchmarks and real-world networks. 

Several directions remain for future work. First, it would be natural to extend the estimator to other percolation models, such as site percolation or percolation with heterogeneous edge weights. Second,  it would be of considerable interest to characterize the universality class of \ourestname{}, as the class of graphs on which our estimator is exact or asymptotically exact. The examples discussed in the context of additional assumptions suggest that this class extends beyond locally tree-like graphs, but a complete characterization requires further investigation. Finally, applying \ourestname{} to very large real-world networks would test its scalability and robustness in practice.


Our approach has some limitations. We first note that our percolation threshold estimate relies on extracting neighbourhoods of a certain radius \(r\) around a sample of vertices. In networks with a very small diameter, such as strongly small-world graphs, even a relatively small \(r\) can cause the explored neighbourhood to cover a large fraction of the entire graph, making the method lose its locality. This is a limitation inherent to any method that relies on neighbourhood-based exploration. 

A related difficulty arises in networks with rich-club effects, where a small number of highly connected hubs can cause our estimates to be unstable. To address this issue, additional variance-reducing heuristics may be needed, which we leave for future work. Finally, the theoretical consistency of our approach relies on a uniformly bounded maximum degree --- an assumption that may not hold for networks with highly heterogeneous or heavy-tailed degree distributions. However, this limitation is not specific to our approach, as other traditional and advanced estimators offer similarly limited guarantees for such networks.



\bibliographystyle{elsarticle-num}
\bibliography{references}

\newpage
\appendix
\section{Proofs}\label{app:proofs}

\subsection{Comment on Assumption~\ref{assum:uncorr_strong}}\label{app:proof_examples}
\paragraph{UGW trees} For a UGW tree, every vertex $v$ at percolation distance \(r\geq1\) from the root is a non-root vertex whose degree follows distribution \(P_{\mathrm{sb}}\) with mean \(\kappa\). Thus, the expected number of new vertices reached from vertex $v$ is exactly \(p(\kappa-1)\). Therefore, Assumption~\ref{assum:uncorr_strong} holds with equality.

\paragraph{Regular graphs}
Consider a \emph{\(d\)-regular graph}, i.e., a graph in which every vertex has degree exactly \(d\). For such a graph, the degree distribution is concentrated at \(d\), and hence \(\kappa=d\). Every vertex at percolation distance \(r\geq1\) has at least one edge to a vertex in the previous layer. Therefore, at most \(d-1\) edges can lead to new vertices. Since each such edge is independently open with probability \(p\), the expected number of new vertices discovered by exploring a vertex is at most \(p(d-1)=p(\kappa-1)\). Edges that lead to already discovered vertices, which may occur due to cycles, can only decrease this number. Therefore, Assumption~\ref{assum:uncorr_strong} holds.

\subsection{Proof of Proposition~\ref{prop:hmf_bound}}\label{app:proof_prop}

\begin{proof} \textbf{Step 1.} We begin by proving the inequality~\eqref{eq:vs_hmf}. We first fix a root vertex \(\rho\) and a radius \(r \ge 2\). Let \(L_{r-1}:=L_{r-1}(\rho, p)\) denote the set of vertices at a graph distance exactly \(r-1\) from \(\rho\) in the percolation cluster, so that \(Z_{r-1} = |L_{r-1}|\). Consider the formation of layer \(r\) during the BFS exploration. By Assumption~\ref{assum:uncorr_strong}, the expected number of vertices in \(L_r\) that are first discovered when exploring a uniformly chosen vertex, given that this vertex belongs to \(L_{r-1}\), is at most \(p(\kappa-1)\). Therefore, we have
\[
\mathbb{E}[Z_r]
\leq p(\kappa-1)\mathbb{E}[Z_{r-1}].
\]

Dividing both sides of the equation by \(\mathbb{E}[Z_{r-1}]\), we can show that for any \(r \ge 2\) and \(p \in [0,1]\), the following inequality hods:
\[
b(p, r) = \frac{\mathbb{E}[Z_{r}]}{\mathbb{E}[Z_{r-1}]} \le p(\kappa - 1) =: b_{MF}(p).
\]

Now, consider an arbitrary \(p' < p_c^{MF} = 1/(\kappa - 1)\). For such $p'$, the branching factor is strictly less than unity:
\[
b(p', r) \le p'(\kappa - 1) < 1.
\]

By the definition, we have \(p_c(r) = \inf\{p : b(p, r) \ge 1\}\). This implies that the crossing point cannot lie to the left of \(p_c^{MF}\). Therefore, we end up with:
\[
p_c(r) \ge p_c^{MF}.
\]

\textbf{Step 2.}
For a UGW tree, there are no cycles. Therefore, every open forward edge originating from \(L_{r-1}\) leads to a new vertex, and the number of newly discovered vertices \(Z_r\) is exactly equal to the number of such open edges. Since the degree of a non-root vertex is distributed according to \(P_{\mathrm{sb}}\) with mean \(\kappa\), it has an expected \(\kappa-1\) forward edges, each of which is retained independently with probability \(p\). Thus,
\[
\mathbb{E}[Z_r]
=
p(\kappa-1)\mathbb{E}[Z_{r-1}].
\]

This directly yields
\(b(p,r)=p(\kappa-1)=b_{MF}(p)\) for any
\(r\geq2\), and consequently
\(p_c(r)=p_c^{MF}\) for any \(r\geq2\).

\end{proof}

\subsection{Proof of Theorem~\ref{thm:lbfs_consistency}}\label{app:proof_thm}

Before proceeding with the proof, we recall two standard results that will be essential. First, for Benjamini--Schramm convergence, the following lemma holds (see Section 2.5 of~\cite{vanDerHofstad2024}):

\begin{lemma}[Benjamini--Schramm]\label{lm:b_shm}
Let \(\{G_n\}\) be a sequence of finite graphs with \(|V_n| \to \infty\), where each \(G_n\) is rooted at a uniformly chosen vertex \(\rho_n \in V_n\). Assume the sequence has uniformly bounded maximum degree, converging locally weakly to a rooted infinite graph \((G^*, \rho)\). Then for any bounded local observable \(\varphi\) (depending only on a finite \(r\)-neighbourhood of the root),
\[
\lim_{n \to \infty} \mathbb{E}_{\rho_n}[\varphi] = \mathbb{E}_{\rho}[\varphi],
\]
where \(\mathbb{E}_{\rho_n}[\cdot]\) and \(\mathbb{E}_{\rho}[\cdot]\) denote the expectations with respect to the uniform root selection in \(G_n\) and the root distribution of \(G^*\), respectively.
\end{lemma}

Second, we formulate a lemma on the convergence of polynomials (Theorem 3.3 of~\cite{ParkYoonLee2016}) that relates pointwise convergence to uniform convergence

\begin{lemma}[Polynomial convergence]\label{lem:polynomial_convergence}
Let \(\{f_n\}_{n=1}^{\infty}\) be a sequence of real polynomials of degree at most \(M\ge 0\). If \(f_n(x)\) converges at \(M+1\) distinct points, then the sequence \(f_n\) converges uniformly to a polynomial of degree at most \(M\) on every bounded interval in \(\mathbb{R}\).
\end{lemma}

Equipped with these results, we are now in a position to prove Theorem~\ref{thm:lbfs_consistency}.

\begin{proof}
\textbf{Step 1.}
We begin by proving the convergence in Eq.~\eqref{eq:cons_bf}. We first consider the inner limit as \(n\to\infty\) for a fixed radius \(r\geq1\). For this purpose, we apply Lemma~\ref{lm:b_shm} to the local observables \(Z_d\) for \(d\in\{r-1,r\}\). Indeed, for a fixed \(p\), the expectation of \(Z_d\) over percolation realizations, conditional on the rooted graph, depends only on the \(d\)-neighbourhood of the root and is bounded by \(\Delta^d\). Thus, it is a bounded local observable. Therefore, we have
\[
\mathbb{E}^{(n)}[Z_d]
\xrightarrow[n\to\infty]{}
\mathbb{E}^*[Z_d],
\]
where \(\mathbb{E}^{(n)}[\cdot]\) and \(\mathbb{E}^*[\cdot]\) denote the expectations for \(G_n\) and \(G^*\), respectively.

Hence, as \(n \to \infty\), we end up with 
\[
\lim_{n \to \infty} b_n(p, r) = \frac{\mathbb{E}^*[Z_r]}{\mathbb{E}^*[Z_{r-1}]} =: b^*(p, r).
\]

Next, taking the limit as \(r\to\infty\) and applying the definition of the asymptomatic branching factor \(b_{G^*}(p):=\lim_{r\to\infty}b^*(p,r)\), we obtain Eq.~\eqref{eq:cons_bf}.

\textbf{Step 2.}
We now prove Eq.~\eqref{eq:cons_pc}. We first take the limit as \(n \to \infty\) for a fixed \(r\). In Step 1, we established pointwise convergence \(b_n(p, r) \to b^*(p, r)\) for all \(p \in [0,1]\). However, pointwise convergence alone does not guarantee the convergence of the points at which these functions first reach the value 1. On the other hand, if the convergence were uniform, then the functions \(b_n(\cdot, r)\) would be globally constrained to remain within a small neighbourhood of \(b^*(\cdot, r)\). This would prevent them from deviating or oscillating. Since \(b^*(\cdot, r)\) crosses unity upwards, this global proximity ensures that the crossing point of \(b_n(\cdot, r)\) remains close that of \(b^*(\cdot, r)\). 

To upgrade pointwise convergence to uniform convergence, we apply Lem\-ma~\ref{lem:polynomial_convergence} to \(\mathbb{E}^{(n)}[Z_d]\) for \(d\in\{r-1,r\}\). Indeed, \(\mathbb{E}^{(n)}[Z_d]\) is a polynomial in \(p\) with degree bounded by \(\Delta^d\). Therefore, we obtain uniform convergence of \(\mathbb{E}^{(n)}[Z_d]\) on \([0,1]\), which in turn implies that \(b_n(p,r)\) converges uniformly.

By the assumption of the theorem, \(b^*(p, r)\) is strictly increasing in the neighbourhood of its crossing point with unity, yielding:
\[
\lim_{n \to \infty} p_c^n(r) = p_c^*(r),
\]
where \(p_c^*(r) := \inf\{p \in [0,1] : b^*(p, r) \ge 1\}\).

Finally, we take the limit as \(r \to \infty\). By the assumption of the theorem, \(b_{G^*}(p)\) is strictly increasing in a neighbourhood of \(p_c(G^*)\). Because of pointwise convergence and continuity, \(b^*(\cdot,r)\) crosses unity within an
arbitrarily small neighbourhood of \(p_c(G^*)\). Then, since the crossing is unique, it is precisely \(p_c^*(r)\).
Therefore,
\[
\lim_{r \to \infty} p_c^*(r) = p_c(G^*).
\]

Combining the limits over \(n\) and \(r\) gives the final result stated in Eq.~\eqref{eq:cons_pc}.
\end{proof}


\section{Experimental Details}\label{app:exp_dit}

\subsection{Monte Carlo Reference Estimate}\label{app:monte_carlo}

We define the reference percolation threshold as the point at which the mean relative size of the largest connected component, $S(p)$, grows most rapidly. Specifically, for each edge retention probability $p$, we generate $n_{real}$ independent bond-percolation realizations (we use $n_{real} = 200$) and evaluate $S(p)$ (normalized by the number of nodes $N$) across Monte Carlo trials. Then, we approximate $dS/dp$ and find the value of $p$ at which the derivative attains its maximum.

\subsection{Degree-Preserving Randomization Procedure}\label{app:degree_preserving}

We apply the Degree-Preserving Randomization procedure, following the double-edge swap algorithm described in Section 3.3 of~\cite{Clerck2027DegreePreserving}. At each step, two edges $(u,v)$ and $(x,y)$ are selected uniformly at random, and replaced by $(u,x)$ and $(v,y)$, provided that the new edges do not already exist. This swap operation preserves the degree of every vertex, while progressively destroying the local cyclic structure (triangles, squares, etc.) of the original graph. 

\subsection{Nanotube-Polymer Stick Model (Stick3D)}\label{app:stick3d}

Conductive polymer composites, created by dispersing conductive nano\-fillers (such as carbon nanotubes) into an insulating polymer matrix, exhibit a sharp insulator-to-conductor transition when the filler concentration reaches a percolation threshold. To model this physical process, we employ a three-dimensional stick percolation model based on~\cite{Kim2025NanotubePolymer}. 

In this model, each conductive filler is represented as a rigid stick (a 1D segment) of length \(l\) placed randomly within a cubic volume \([0, L]^3\). The orientation of each stick is drawn from a truncated normal distribution for the polar angle, with a standard deviation of \(15^\circ\), allowing us to control the degree of structural anisotropy. The resulting network consists of \(N\) sticks acting as nodes. Two sticks are connected by an edge if the minimum 3D distance between their segments is less than a critical cutoff distance \(d_{cut}\), which represents direct physical contact or the maximum gap for electron tunnelling. Percolation on this spatial network directly mimics the emergence of a macroscopic conductive path through the polymer composite.

\subsection{Hyperparameters of Syntetic Models}\label{app:synth_params}

For ER, we set the number of edges \(M=3N=90000\). For BA, the number of edges attached to each new node is \(m=3\). For WS, the number of nearest neighbours is set to \(K=6\) and the rewiring probability is set to \(p_{rew}=0.1\). For the cactus graph, we use the number of cycles \(c=N/5=6000\), with cycle sizes drawn from a Poisson distribution with mean \(5\) and clipped to be at least \(3\). For Stick3D, we use $l = 1.5$, $L = 10.0$, and \(d_{cut} = 0.05\) (see~\ref{app:stick3d}).

\subsection{Description of Real-World Networks}\label{app:real_networks}

The real-world networks evaluated in Tables~\ref{tab:social_results} and~\ref{tab:infra_results} can be divided into two classes. The social networks include co-authorship graphs (GrQc, CondMat, HepTH, DBLP, see~\cite{co-authorship}) and online platform interactions (TV-shows, LastFM-Asia, Deezer-HR, Amazon, see~\cite{co-authorship}). The spatial infrastructure networks include a power grid (PolishGrid~\cite{ACTIVSg}, USpowerGrid~\cite{USpowerGrid}, RTE7000~\cite{RTE7000}, ACTIVSg~\cite{ACTIVSg} for 10k and 70k) and road networks (city-LA, city-London, see~\cite{city}). For all networks, after downloading, we retain only the largest connected component.

\section{Additional Experiments}\label{app:add_exp}

\begin{table}[!t]
\centering
\caption{Ablation study on \(r\) for \ourestname{} with fixed \(n_{\mathrm{sample}}=100\) and \(n_{\mathrm{sims}}=100\) on the USpowerGrid network. The estimation closest to the reference \(p_c^{\mathrm{MC}} \approx 0.736\) is \textbf{bolded}.}
\label{tab:ablation_r}
\renewcommand{\arraystretch}{1.2}
\footnotesize
\begin{tabular}{c c c c c c}
\toprule
\ourestname{}, \(r\) & 2 & 3 & 4 & 5 & 6 \\
\midrule
 \(\hat{p_c}(r)\)& 0.417 & 0.442 & 0.434 & 0.467 & \textbf{0.478} \\
\midrule
rMAE (\%) & 43\% & 40\% & 41\% & 37\% & \textbf{35\%} \\
\bottomrule
\end{tabular}
\end{table}

In this section, we conduct ablation experiments on \ourestname{} parameters $r$, $n_{sample}$, and $n_{sims}$. For this purpose, we use the USpowerGrid network~\cite{USpowerGrid} as a workhorse topology.

To investigate the effect of the radius on the accuracy of \ourestname{}, we vary \(r\), which controls the size of the neighbourhood explored from each root. As \(r\) increases, the estimator accounts for cycles of increasing length up to $2r$. Table~\ref{tab:ablation_r} shows the resulting estimates \(\hat{p}_c(r)\) of \ourestname{}. Note that although the estimates improve as \(r\) increases, the improvement is not monotonic, since the number of vertices per layer may fluctuate irregularly across the graph. This behaviour is expected given the local nature of our estimator. Nevertheless, the overall trend in rMAE suggests that accounting for longer cycles leads to more accurate estimates of the percolation threshold.



Next, we examine how the number of sampled roots affects the estimation performance of our method. Table~\ref{tab:ablation_nsamples} shows the results for varying $n_{sample}$ and fixed $r=3$, $n_{sims}=100$, providing the mean estimate and its standard deviation over five random seeds, which control both the root sampling and the percolation realizations. As \(n_{sample}\) grows, the standard deviation decreases without shifting the expected value. This indicates that \ourestname{} is consistent when provided with a sufficient number of samples.

Finally, we assess the robustness of \ourestname{} with respect to the number of Monte Carlo simulations \(n_{\mathrm{sims}}\), keeping \(r=3\) and \(n_{\mathrm{sample}}=100\) fixed. Table~\ref{tab:ablation_nsims} shows that the mean increases slightly while the standard deviation remains essentially unchanged across all values of \(n_{\mathrm{sims}}\), as computed over five random seeds. This indicates that the variance is primarily influenced by the choice of sampled roots rather than by the number of simulations.

\begin{table}[!t]
\centering
\caption{Ablation study on \(n_{\mathrm{sample}}\) for \ourestname{} with fixed \(r=3\) and \(n_{\mathrm{sims}}=100\) on the \texttt{USpowerGrid} network. The reported values are the mean \(\pm\) standard deviation (std) computed over 5 random seeds. The Monte Carlo reference estimate is \(p_c^{\mathrm{MC}} \approx 0.736\).}
\label{tab:ablation_nsamples}
\renewcommand{\arraystretch}{1.2} 
\resizebox{\columnwidth}{!}{%
\begin{tabular}{l c c c c c}
\toprule
\ourestname{}, $n_{sample}$ & 50 & 100 & 250 & 500 & 1000 \\
\midrule
Mean \(\pm\) std & \(0.415 \pm 0.035\) & \(0.417 \pm 0.020\) & \(0.408 \pm 0.018\) & \(0.419 \pm 0.009\) & \(0.427 \pm 0.006\) \\
\bottomrule
\end{tabular}
}
\end{table}

\begin{table}[!t]
\centering
\normalsize
\caption{Ablation study on \(n_{\mathrm{sims}}\) for \ourestname{} with fixed \(r=3\) and \(n_{\mathrm{sample}}=100\) on the \texttt{USpowerGrid} network. The reported values are the mean \(\pm\) standard deviation (std) computed over 5 random seeds. The Monte Carlo reference estimate is \(p_c^{\mathrm{MC}} \approx 0.736\).}
\label{tab:ablation_nsims}
\footnotesize
\renewcommand{\arraystretch}{1.2} 
\setlength{\tabcolsep}{4pt}
\begin{tabular}{l c c c c c}
\toprule
\ourestname{}, $n_{sims}$ & 25 & 50 & 100 & 250 & 500 \\
\midrule
Mean \(\pm\) std & \(0.416 \pm 0.020\) & \(0.417 \pm 0.028\) & \(0.417 \pm 0.020\) & \(0.422 \pm 0.021\) & \(0.424 \pm 0.021\) \\
\bottomrule
\end{tabular}
\end{table}

\end{document}